\documentclass[aps,prd,12pt,nofootinbib,superscriptaddress,longbibliography]{revtex4-2}
\usepackage{amsmath,amssymb,bm,graphicx}
\usepackage{CJKutf8}
\usepackage{hyperref}
\usepackage{orcidlink}
\usepackage{indentfirst}

\hypersetup{
	colorlinks=true,
	linkcolor=blue,
	citecolor=blue,
	urlcolor=blue,
}

\begin{document}

\begin{CJK*}{UTF8}{gbsn}

\title{Electromagnetic self-force on a charged particle in a circular orbit around a Reissner-Nordstr\"om black hole}

\author{Xuchen Lu (路旭晨)
\orcidlink{0000-0002-9093-9059}}
\email{luxuchen@nbu.edu.cn}
\affiliation{Zhejiang Key Laboratory of Extreme Universe,
Institute of Fundamental Physics and Quantum Technology,
Department of Physics, School of Physical Science and Technology, Ningbo
University, Ningbo, Zhejiang 315211, China}

\author{Qing Gao (郜青)
\orcidlink{0000-0003-3797-4370}}
\email{gaoqing1024@swu.edu.cn}
\affiliation{School of Physical Science and Technology, Southwest University, Chongqing 400715, China}

\author{Yungui Gong (龚云贵)
\orcidlink{0000-0001-5065-2259}}
\email{gongyungui@nbu.edu.cn}
\affiliation{Zhejiang Key Laboratory of Extreme Universe,
Institute of Fundamental Physics and Quantum Technology, Department of Physics, School of Physical Science and Technology, Ningbo University, Ningbo, Zhejiang 315211, China}

\author{\mbox{Bokai Zhang (张博凯)
\orcidlink{0009-0004-8123-1894}}}
\email{bkzhang07@163.com}
\affiliation{School of Physics, Huazhong University of Science and Technology, 1037 LuoYu Rd, Wuhan, Hubei 430074, China}

\author{Chao Zhang (张超)
\orcidlink{0000-0001-8829-1591}}
\email{zhangchao1@swu.edu.cn}
\affiliation{School of Physical Science and Technology, Southwest University, Chongqing 400715, China}

\author{Wenting Zhou (周文婷)
\orcidlink{0000-0003-4046-753X}}
\email{zhouwenting@nbu.edu.cn}
\affiliation{Zhejiang Key Laboratory of Extreme Universe,
Institute of Fundamental Physics and Quantum Technology, Department of Physics, School of Physical Science and Technology, Ningbo University, Ningbo, Zhejiang 315211, China}

\begin{abstract}
Self-force theory is essential for modeling extreme mass-ratio inspirals, including charged binaries in which background electromagnetic fields drive nongeodesic motion.
In this work, we develop a frequency-domain Lorenz-gauge framework to compute the electromagnetic self-force on a charged particle in circular orbit in a fixed Reissner-Nordstr\"om (RN) spacetime, deriving and numerically verifying the acceleration-dependent contribution to the radial mode-sum regularization parameter alongside high-precision energy-balance checks against asymptotic fluxes.
Comparing RN and Schwarzschild orbits at fixed areal radius shows that the dissipative component deviates much more strongly than the conservative radial component, because the background Coulomb force shifts the orbital frequency and is strongly amplified by dipole radiation, whereas the leading radial self-force is governed by mass-induced curvature repulsion.
\end{abstract}

\maketitle
\end{CJK*}

\section{Introduction}
\label{sec:intro}

Future space-based observatories, including LISA~\cite{Danzmann:1997hm,LISA:2017pwj}, TianQin~\cite{TianQin:2015yph}, and Taiji~\cite{Hu:2017mde}, will open the millihertz band to precision gravitational-wave astronomy. Extreme-mass-ratio inspirals (EMRIs), in which a stellar-mass compact object spirals into a supermassive black hole, are among the most important sources for these detectors. Because an EMRI spends an extended period deep in the strong-field regime and accumulates on the order of $10^5$ orbital cycles before merger~\cite{Barack:2018yvs,Pound:2021qin}, its emitted waveform encodes a detailed map of the central spacetime geometry and provides a sensitive probe of both fundamental physics and galactic environments~\cite{Babak:2017tow,Berry:2019wgg,Destounis:2020kss,Cardoso:2021wlq,Dai:2023cft,Zhang:2024ogc,Zhao:2024bpp,Zhao:2026yis}.

One notable target for such observations is whether black holes and compact objects carry net electric or hidden $U(1)$ charge. Although ambient plasma and electron-positron pair production typically discharge astrophysical black holes~\cite{Gibbons:1975kk,Gong:2019aqa}, net charge can still arise through charged stellar collapse~\cite{deFelice:1999qp,Ray:2003gt}, the Wald mechanism in magnetic fields~\cite{Wald:1974np}, or hidden $U(1)$ dark sectors~\cite{Cardoso:2016olt}. Such charges alter binary dynamics, merger rates, and parameter estimation~\cite{Jai-akson:2017ldo,Liu:2020cds,Liu:2022wtq,Christiansen:2020pnv}, yet ground-based detections like GW150914 still allow charge-to-mass ratios up to $0.3$~\cite{Bozzola:2020mjx}. By contrast, space-based EMRI observations around Schwarzschild~\cite{Zhang:2022hbt}, Kerr~\cite{Zhang:2023vok}, and charged black holes~\cite{Zhu:2018tzi,Burton:2020wnj} can probe far smaller values, with charge-to-mass ratios down to the $10^{-3}$ level leaving detectable phase imprints in the gravitational waveform.

Extracting such subtle charge imprints from long EMRI waveforms requires accurate strong-field modeling of the binary's orbital evolution, and the self-force formalism provides a key framework~\cite{Mino:1996nk,Quinn:1996am,Poisson:2011nh,Barack:2018yvs,Pound:2021qin,LISAConsortiumWaveformWorkingGroup:2023arg}. For an electrically charged particle, the curved-spacetime self-force was derived by DeWitt and Brehme and corrected by Hobbs~\cite{DeWitt:1960fc,Hobbs:1968}. Their equation combines a nonlocal tail integral over the past worldline with local acceleration and Ricci-curvature terms that enter directly in electrovacuum spacetimes~\cite{Pfenning:2000zf,Poisson:2011nh}. Equivalently, the Detweiler--Whiting decomposition expresses the self-force as the Lorentz force produced by a smooth regular field~\cite{Detweiler:2002mi}. Practical calculations extract this regular field mainly via effective-source puncture schemes~\cite{Barack:2007jh,Vega:2007mc} or mode-sum regularization~\cite{Barack:1999wf,Mino:2001mq,Barack:2002bt,Haas:2006ne,Heffernan:2012su,Heffernan:2012vj}, where large-multipole singular pieces are subtracted mode by mode. For accelerated worldlines, these subtraction parameters were derived by Linz, Friedman, and Wiseman~\cite{Linz:2014pka} and illustrated explicitly for accelerated scalar charges in Schwarzschild spacetime~\cite{Heffernan:2017cad}.

Most explicit calculations of the electromagnetic self-force around black holes have focused on uncharged backgrounds. Outside a Schwarzschild black hole, a static electric charge experiences a repulsive self-force~\cite{Smith:1980tv,Burko:1999zy}, unlike a static scalar charge whose self-force vanishes~\cite{Wiseman:2000rm}. For orbiting charges in Schwarzschild spacetime, the electromagnetic self-force has been computed along circular~\cite{Haas:2011np,Heffernan:2012su} and eccentric geodesics~\cite{Haas:2011np}, and an analytic effective source was recently constructed~\cite{Lu:2026xmj} using a vector-harmonic decomposition~\cite{Rosa:2011my}. In Kerr spacetime, Torres and Dolan obtained both the radial self-force and the orbital energy-loss rate on equatorial circular geodesics, confirming energy balance against the fluxes at infinity and across the horizon~\cite{Torres:2020fye}. Extending these studies to a Reissner-Nordstr\"om (RN) black hole introduces both a background electric force on the particle and a modified geometry through which its field propagates.

Existing self-force studies in RN spacetime have addressed complementary cases. For a scalar charge on a circular geodesic, the self-force has been investigated using post-Newtonian expansions~\cite{Bini:2016egn}, mode-sum regularization verified against boundary fluxes~\cite{Castillo:2018ibo}, and analytic expansions in the extremal limit~\cite{DiRusso:2026acn}. For an electric charge, closed-form electrostatic fields and self-forces are known for particles held at rest~\cite{Bini:2006dp}. In addition, radial infall into near-extremal RN black holes has been analyzed~\cite{Isoyama:2011ea,Zimmerman:2012zu}, showing that the subleading radial subtraction acquires an explicit black-hole charge contribution~\cite{Zimmerman:2012zu}.

Including metric backreaction poses a separate problem because the background electric field couples linearized gravitational and electromagnetic perturbations at first order~\cite{Zimmerman:2014uja,Linz:2014vja}. In that coupled regime, quasicircular inspirals into RN black holes have been evolved using gravitational and electromagnetic fluxes for both neutral~\cite{Zhu:2018tzi} and charged~\cite{Burton:2020wnj} secondaries. Here, we instead hold the RN metric fixed, retain the background Lorentz force, and compute the local electromagnetic self-force on a circular orbit using a frequency-domain Lorenz-gauge mode-sum method. Unlike flux-balance approaches, this local calculation also determines the radial self-force, allowing us to test the explicit acceleration contribution to the mode-sum subtraction directly against the large-multipole limit of the numerical modes. For the temporal component, symmetry eliminates singular subtraction, and we verify the local energy-loss rate against independently computed fluxes at infinity and across the horizon. Comparing like-charge and opposite-charge orbits at fixed areal radius probes how acceleration and frequency shifts affect the self-force in the same geometry, revealing a clear charge-sign dependence even after factoring out $q^2$, especially in the energy-loss rate.

The remainder of the paper is organized as follows. Section~\ref{sec:field} describes the circular orbit, the Lorenz-gauge field equations, and the construction of the retarded solution. Section~\ref{sec:sf} reconstructs the local force modes and derives the mode-sum regularization parameters. Section~\ref{sec:results} presents our numerical validation tests together with the dependence on charge sign and orbital radius, and Sec.~\ref{sec:conclusion} summarizes our conclusions. Throughout this work we use geometrized units with $G = c = 1$ and metric signature $(-,+,+,+)$.

\section{Field equations and Fourier-harmonic decomposition}
\label{sec:field}

\subsection{Orbit parameterization}
\label{sec:orbit}

We consider a test body of mass $\mu$ and electric charge $q$ moving on a circular orbit around a central RN black hole of mass $M$ and charge $Q$.
In Schwarzschild-like coordinates $x^\alpha = (t, r, \theta, \phi)$, the background line element reads
\begin{equation}
\label{eq:ds}
 ds^2 = -f(r)\,dt^2 + f(r)^{-1}\,dr^2 + r^2\bigl(d\theta^2 + \sin^2\theta\,d\phi^2\bigr),
\end{equation}
where $f(r) = 1 - 2M/r + Q^2/r^2$. We restrict attention to a subextremal black hole ($|Q| < M$), whose outer event horizon lies at $r_+ = M + \sqrt{M^2 - Q^2}$. The background electromagnetic four-potential sourced by the black hole is
\begin{equation}
\label{eq:Am}
 A^{\text{M}}_\alpha\,dx^\alpha = -\frac{Q}{r}\,dt,
\end{equation}
in a gauge where $A^{\text{M}}_\alpha$ vanishes at spatial infinity.

We work in the test-body limit ($\mu, |q| \ll M$) and define the dimensionless specific charge $\tilde{q} \equiv q/\mu$.
The particle's worldline $x_p^\alpha(\tau)$ is parametrized by proper time $\tau$, with four-velocity $u^\alpha = dx_p^\alpha/d\tau$ normalized by $u^\alpha u_\alpha = -1$.
Without loss of generality, spherical symmetry allows us to confine the motion to the equatorial plane, $\theta_p = \pi/2$.
At leading order (neglecting the self-force), the particle moves under the background Lorentz force. Stationarity and axisymmetry then imply the conservation of the $t$ and $\phi$ components of the specific canonical four-momentum $p_\alpha = u_\alpha + \tilde{q} A^{\text{M}}_\alpha$, yielding the specific energy $\mathcal{E} =-p_t$ and specific angular momentum $\mathcal{L} = p_\phi$,
\begin{equation}
\label{eq:cons}
 \mathcal{E} = f(r) u^t + \frac{\tilde{q}Q}{r}, \quad \mathcal{L} = r^2 u^\phi,
\end{equation}
with $r \equiv r_p(\tau)$. Substituting $u^t$ and $u^\phi$ from Eq.~\eqref{eq:cons} into $u^\alpha u_\alpha = -1$ gives the radial equation of motion,
\begin{equation}
\label{eq:rad}
 (u^r)^2 = \mathcal{R}(r; \mathcal{E}, \mathcal{L})
 \equiv \left(\mathcal{E} - \frac{\tilde{q}Q}{r}\right)^2
 - f(r)\left(1 + \frac{\mathcal{L}^2}{r^2}\right).
\end{equation}

Specializing to a timelike circular orbit at radius $r = r_0 > r_+$ requires $\mathcal{R}(r_0; \mathcal{E}, \mathcal{L}) = 0$ and $\partial_r \mathcal{R}(r_0; \mathcal{E}, \mathcal{L}) = 0$.
Writing $f_0 \equiv f(r_0)$, choosing the positive azimuthal orientation ($u^\phi > 0$), and selecting the future-directed branch ($u^t > 0$) that connects smoothly to large radii, we obtain
\begin{equation}
\label{eq:EL}
\begin{split}
 \mathcal{E} &= \frac{\tilde{q}Q}{r_0}
 + \frac{2 r_0 f_0}{\tilde{q}Q + \sqrt{(\tilde{q}Q)^2 + 4(r_0^2 - 3Mr_0 + 2Q^2)}}, \\
 \mathcal{L} &= r_0 \sqrt{\frac{(\mathcal{E} - \tilde{q}Q/r_0)^2}{f_0} - 1}.
\end{split}
\end{equation}
From Eq.~\eqref{eq:cons}, the orbital angular frequency is
\begin{equation}
\label{eq:freq}
 \Omega \equiv \frac{d\phi_p}{dt} = \frac{u^\phi}{u^t}
 = \frac{f_0 \mathcal{L}}{r_0^2(\mathcal{E} - \tilde{q}Q/r_0)}.
\end{equation}

For $\tilde{q}Q \neq 0$, the background electric field renders the circular orbit nongeodesic.
From the Lorentz-force equation $a^\alpha \equiv u^\beta \nabla_\beta u^\alpha = \tilde{q} g^{\alpha\gamma} F^{\text{M}}_{\gamma\beta} u^\beta$, where $F^{\text{M}}_{\alpha\beta} \equiv \partial_\alpha A^{\text{M}}_\beta - \partial_\beta A^{\text{M}}_\alpha$ has nonvanishing components $F^{\text{M}}_{rt} = -F^{\text{M}}_{tr} = Q/r^2$, the four-acceleration along the orbit is
\begin{equation}
\label{eq:acc}
 a^r = \frac{\tilde{q}Q f_0}{r_0^2}\,u^t, \quad a^t = a^\theta = a^\phi = 0.
\end{equation}
The four-acceleration thus points radially outward for like charges ($\tilde{q}Q > 0$) and inward for opposite charges ($\tilde{q}Q < 0$).

\subsection{Multipole decomposition}
\label{sec:field-modes}

Neglecting metric perturbations, we write the total electromagnetic four-potential on the fixed RN background as $A_\alpha^{\text{M}} + A_\alpha$.
In the Lorenz gauge, $\nabla_\alpha A^\alpha = 0$, the perturbation $A^\alpha$ satisfies
\begin{equation}
\label{eq:wave}
 \Box A^\alpha - R^\alpha{}_\beta A^\beta = -4\pi J^\alpha,
\end{equation}
sourced by the point-particle four-current
\begin{equation}
\label{eq:currint}
 J^\alpha = q \int u^\alpha
 \frac{\delta^{(4)}\bigl(x - x_p(\tau)\bigr)}{\sqrt{-g}}\,d\tau.
\end{equation}
For an equatorial circular orbit at $r = r_0$ with $\phi_p(t) = \Omega t$, integrating over $\tau$ and using $u^\alpha / u^t = (1, 0, 0, \Omega)$ gives
\begin{equation}
\label{eq:curr}
 J^\alpha = \frac{q}{r_0^2}(1, 0, 0, \Omega)\,
 \delta(r - r_0)\,\delta(\cos\theta)\,\delta(\phi - \Omega t).
\end{equation}

Following Refs.~\cite{Lu:2026xmj,Rosa:2011my}, we expand $A_\alpha$ in a covariant vector-spherical-harmonic basis $Z_\alpha^{(i)\ell m}$ as
\begin{equation}
\label{eq:vexp}
 A_\alpha(t, r, \theta, \phi)
 = \frac{1}{r}\sum_{\ell=0}^{\infty}\sum_{m=-\ell}^{\ell}
   \sum_{i\in I_\ell} c_i A^{(i)}_{\ell m}(t, r)
   Z_\alpha^{(i)\ell m}(r, \theta, \phi).
\end{equation}
With scalar spherical harmonics $Y_{\ell m}(\theta, \phi)$ normalized by $\int |Y_{\ell m}|^2\,d\Omega = 1$ and $\lambda \equiv \ell(\ell + 1)$, the basis vectors in $(t, r, \theta, \phi)$ components are
\begin{equation}
\label{eq:vbasis}
\begin{aligned}
 Z_\alpha^{(1)\ell m} &= \bigl(Y_{\ell m},\, 0,\, 0,\, 0\bigr), \\
 Z_\alpha^{(2)\ell m} &= \bigl(0,\, Y_{\ell m}/f,\, 0,\, 0\bigr), \\
 Z_\alpha^{(3)\ell m} &= \frac{r}{\sqrt{\lambda}}
  \bigl(0,\, 0,\, \partial_\theta Y_{\ell m},\, \partial_\phi Y_{\ell m}\bigr), \\
 Z_\alpha^{(4)\ell m} &= \frac{r}{\sqrt{\lambda}}
  \left(0,\, 0,\, \frac{1}{\sin\theta}\partial_\phi Y_{\ell m},\,
  -\sin\theta\,\partial_\theta Y_{\ell m}\right).
\end{aligned}
\end{equation}
For $\ell \ge 1$, the index set is $I_\ell = \{1, 2, 3, 4\}$ with $c_1 = c_2 = 1$ and $c_3 = c_4 = 1/\sqrt{\lambda}$ ,
and modes $i = 1, 2, 3$ have even parity and $i = 4$ has odd parity.
For the monopole ($\ell = 0$), $Y_{00}$ is constant and $I_0 = \{1, 2\}$.

Because $t$ and $\phi$ enter the source~\eqref{eq:curr} solely through $\phi - \Omega t$ while the harmonics vary azimuthally as $e^{im\phi}$, each $(\ell, m)$ mode oscillates at a single frequency $\omega = m\Omega$,
\begin{equation}
\label{eq:vfreq}
 A^{(i)}_{\ell m}(t, r) = A^{(i)}_{\ell m}(r)\,e^{-i\omega t},
 \quad \omega = m\Omega.
\end{equation}
Hereafter we suppress $(\ell, m)$ on the radial amplitudes and sources, writing $A^{(i)} \equiv A^{(i)}_{\ell m}(r)$ and $J^{(i)} \equiv J^{(i)}_{\ell m}(r)$.

Introducing the tortoise coordinate $r_*$ via $dr_*/dr = f^{-1}$, along with $\partial_* \equiv f\partial_r$ and $\mathcal{D}_{\ell\omega} \equiv \partial_*^2 + \omega^2 - f\lambda/r^2$, we substitute Eqs.~\eqref{eq:vexp} and~\eqref{eq:vfreq} into Eq.~\eqref{eq:wave} via the identity
\begin{equation}
\label{eq:fid}
\begin{split}
 \Box A^\alpha - R^\alpha{}_\beta A^\beta
 &= \nabla_\beta \delta F^{\beta\alpha} + \nabla^\alpha(\nabla_\beta A^\beta), \\
 \delta F_{\alpha\beta} &\equiv \partial_\alpha A_\beta - \partial_\beta A_\alpha.
\end{split}
\end{equation}
Projecting onto the basis~\eqref{eq:vbasis} gives the radial equations
\begin{subequations}
\label{eq:pot1-4}
\begin{align}
 \mathcal{D}_{\ell\omega} A^{(1)}
  - f'\bigl(\partial_* A^{(1)} + i\omega A^{(2)}\bigr)
  &= J^{(1)}, \\
 \mathcal{D}_{\ell\omega} A^{(2)}
  - f'\bigl(\partial_* A^{(2)} + i\omega A^{(1)}\bigr)
  \quad\ & \nonumber \\
  - \frac{2f^2}{r^2}\bigl(A^{(2)} - A^{(3)}\bigr)
  &= J^{(2)}, \\
 \mathcal{D}_{\ell\omega} A^{(3)}
  + \frac{2f\lambda}{r^2} A^{(2)}
  &= J^{(3)}, \\
 \mathcal{D}_{\ell\omega} A^{(4)}
  &= J^{(4)},
\end{align}
\end{subequations}
where a prime denotes $d/dr$ (and $A^{(3)} \equiv 0$ for $\ell = 0$).
These equations take the same functional form in terms of $f(r)$ as in Schwarzschild spacetime. By Eq.~\eqref{eq:fid}, the Ricci term $-R^\alpha{}_\beta A^\beta$ in Eq.~\eqref{eq:wave} cancels the $f''$ terms from $\Box A^\alpha$, leaving only $f(r)$ and $f'(r) = 2M/r^2 - 2Q^2/r^3$.
The odd-parity harmonic is divergence free. Its equation contains no explicit $f'$ term when written in the tortoise coordinate.
Thus, $Q^2$ enters the radial operators geometrically through $f(r)$, whereas the background electric field ($\tilde{q}Q$) enters solely through $\Omega$ in $\omega = m\Omega$ and the current sources below.
In terms of the radial amplitudes, the Lorenz-gauge condition reads
\begin{equation}
\label{eq:lor}
 i\omega A^{(1)} + \partial_* A^{(2)}
 + \frac{f}{r}\bigl(A^{(2)} - A^{(3)}\bigr) = 0,
\end{equation}
which serves as an independent consistency check on our matched even-parity retarded solutions.

Projecting the current~\eqref{eq:curr} in the same manner and integrating over the angular delta functions yields the radial sources
\begin{subequations}
\label{eq:potsources}
\begin{align}
 J^{(1)} &= \frac{4\pi q f_0^2}{r_0} Y_{\ell m,p}^*\,\delta(r - r_0), \\
 J^{(2)} &= 0, \\
 J^{(3)} &= -4\pi q f_0 \Omega (\partial_\phi Y_{\ell m})_p^*\,\delta(r - r_0), \\
 J^{(4)} &=  4\pi q f_0 \Omega (\partial_\theta Y_{\ell m})_p^*\,\delta(r - r_0),
\end{align}
\end{subequations}
where the subscript $p$ denotes evaluation at $(\theta, \phi) = (\pi/2, 0)$. By equatorial reflection symmetry, even-parity modes are excited only for even $\ell + m$, and odd-parity modes only for odd $\ell + m$.

\subsection{Boundary conditions and inhomogeneous solutions}
\label{sec:field-matching}

To solve Eqs.~\eqref{eq:pot1-4}, we first construct homogeneous basis solutions in the source-free interior ($r < r_0$) and exterior ($r > r_0$) regions, and then match them across $r = r_0$.

For nonstatic modes ($\omega \neq 0$), we impose purely ingoing waves at the future event horizon and purely outgoing waves at spatial infinity.
In the decoupled odd-parity sector, the interior ($H$) and exterior ($I$) basis solutions expand as
\begin{subequations}
\label{eq:bc}
\begin{align}
 A_H^{(4)} &= e^{-i\omega r_*} \sum_{n \ge 0} h_n (r - r_+)^n, \\
 A_I^{(4)} &\sim e^{+i\omega r_*} \sum_{n \ge 0} \frac{p_n}{r^n},
\end{align}
\end{subequations}
normalized by $h_0 = p_0 = 1$.
In the coupled even-parity sector, $\bm{A} \equiv (A^{(1)}, A^{(2)}, A^{(3)})^{\mathsf{T}}$, transforming to the ingoing null coordinate $v = t + r_*$ yields the radial component $A_r^{(v)} \propto (A^{(2)} - A^{(1)})/(rf)$, so regularity at $r = r_+$ requires $A^{(2)} - A^{(1)} = \mathcal{O}(f)$.
Each interior and exterior basis solution therefore takes the form
\begin{subequations}
\label{eq:bc-even}
\begin{align}
 \bm{A}_H &= e^{-i\omega r_*}
 \begin{pmatrix}
  S - fV \\
  S + fV \\
  C
 \end{pmatrix}, \quad
 \begin{pmatrix}
  S \\ V \\ C
 \end{pmatrix}
 = \sum_{n \ge 0} \bm{h}_n (r - r_+)^n, \\
 \bm{A}_I &\sim e^{+i\omega r_*} \sum_{n \ge 0} \frac{\bm{p}_n}{r^n}.
\end{align}
\end{subequations}
Setting $\bm{h}_0$ and $\bm{p}_0$ to the three standard unit vectors generates three linearly independent basis solutions at each boundary.
Truncated series expansions near $r_+$ and at large $r$ initialize the numerical integration of the homogeneous equations to $r_0$.

For static modes ($m = 0$, $\omega = 0$), the axisymmetric source represents a charged ring carrying a steady azimuthal current, and we require regularity at the horizon and decay at spatial infinity.
Here $J^{(3)} = 0$ and $A^{(1)}$ decouples from $A^{(2)}$ and $A^{(3)}$, which vanish identically; even-$\ell$ modes are purely electrostatic ($A^{(1)}$) and odd-$\ell$ modes purely magnetostatic ($A^{(4)}$).
For $\ell \ge 1$, setting $y \equiv A^{(1)}/r$ and $U \equiv A^{(4)}$ reduces the homogeneous equations to
\begin{equation}
\label{eq:stat}
 (r^2 y')' - \frac{\lambda}{f} y = 0, \quad
 (f U')' - \frac{\lambda}{r^2} U = 0,
\end{equation}
which admit the closed-form interior and exterior basis solutions
\begin{equation}
\label{eq:stat-sol}
 y_{H,I}(r) = \frac{x^2 - 1}{r}\,\frac{dZ_\ell(x)}{dx}, \quad
 U_{H,I}(r) = r^2 y'_{H,I}(r),
\end{equation}
with $Z_\ell = P_\ell$ for $H$ and $Z_\ell = Q_\ell$ for $I$, where $x \equiv (r - M)/\sqrt{M^2 - Q^2}$ and $P_\ell$, $Q_\ell$ are the Legendre functions of the first and second kind.

Across the particle's orbit at $r = r_0$, the $\delta(r - r_0)$ sources in Eqs.~\eqref{eq:potsources} leave $A^{(i)}$ continuous while producing jumps in their first derivatives.
Defining $[B] \equiv B(r_0^+) - B(r_0^-)$ and integrating Eqs.~\eqref{eq:pot1-4} across $r_0$ with $dr_* = dr/f$ gives
\begin{equation}
\label{eq:jumps}
\begin{aligned}
 {}[A^{(i)}] &= 0, \\
 [\partial_* A^{(1)}] &= \frac{4\pi q f_0}{r_0} Y_{\ell m,p}^*, \quad
 [\partial_* A^{(2)}] = 0, \\
 [\partial_* A^{(3)}] &= -4\pi q \Omega (\partial_\phi Y_{\ell m})_p^*, \\
 [\partial_* A^{(4)}] &= 4\pi q \Omega (\partial_\theta Y_{\ell m})_p^*.
\end{aligned}
\end{equation}
Collecting the interior and exterior homogeneous basis solutions into the columns of matrices $H(r)$ and $I(r)$, we write the retarded solution in the even-parity sector as $\mathbf{A}(r) = H(r)\bm{c}_H$ for $r < r_0$ and $\mathbf{A}(r) = I(r)\bm{c}_I$ for $r > r_0$.
Imposing Eq.~\eqref{eq:jumps} yields the linear matching system
\begin{equation}
\label{eq:match}
 \left.
 \begin{pmatrix}
  -H & I \\
  -\partial_* H & \partial_* I
 \end{pmatrix}
 \right|_{r_0}
 \begin{pmatrix}
  \bm{c}_H \\
  \bm{c}_I
 \end{pmatrix}
 =
 \begin{pmatrix}
  \mathbf{0} \\
  [\partial_* \mathbf{A}]
 \end{pmatrix},
\end{equation}
which determines the six coefficients $(\bm{c}_H, \bm{c}_I)$, and an analogous $2 \times 2$ system determines the two coefficients for $A^{(4)}$ in the odd-parity sector.
Finally, for the static monopole ($\ell = 0$) at fixed black-hole charge, Gauss's law directly gives the monopole perturbation $\delta F_{rt} = 0$ for $r < r_0$ and $\delta F_{rt} = q/r^2$ for $r > r_0$.

\section{Electromagnetic self-force}
\label{sec:sf}

On the fixed RN background, the retarded four-potential $A_\alpha^{\text{ret}}$ of a point charge diverges on the particle's worldline.
According to the Detweiler--Whiting decomposition~\cite{Detweiler:2002mi}, the Lorenz-gauge retarded four-potential in a local neighborhood of the worldline splits as
\begin{equation}
\label{eq:dw}
 A_\alpha^{\text{ret}} = A_\alpha^{\text{S}} + A_\alpha^{\text{R}}.
\end{equation}
The singular potential $A_\alpha^{\text{S}}$ satisfies the same sourced field equation as $A_\alpha^{\text{ret}}$, shares its local singular structure, and exerts no force on the particle.
For the charged circular orbits studied here, this local structure includes the leading Coulomb field together with corrections from spacetime curvature and the background four-acceleration.
The regular potential $A_\alpha^{\text{R}} = A_\alpha^{\text{ret}} - A_\alpha^{\text{S}}$ is smooth on the worldline and obeys the homogeneous equation
\begin{equation}
\label{eq:hom}
 \Box A_\alpha^{\text{R}}
 - R_\alpha{}^\beta A_\beta^{\text{R}} = 0
\end{equation}
in its neighborhood.

The electromagnetic self-force acting on the particle is the Lorentz force produced by the regular field on the worldline.
Defining $\delta F_{\alpha\beta}^{\text{R}} \equiv \partial_\alpha A_\beta^{\text{R}} - \partial_\beta A_\alpha^{\text{R}}$, we have at an orbital event $x_p$
\begin{equation}
\label{eq:sf}
\begin{split}
 F^\alpha_{\text{self}}(x_p)
 &= q\,\delta F^{\text{R}\,\alpha}{}_\beta(x_p)\,u^\beta \\
 &= q\left.
    \bigl(g^{\alpha\gamma} u^\beta - g^{\alpha\beta} u^\gamma\bigr)
    \partial_\gamma A_\beta^{\text{R}}
    \right|_{x_p}.
\end{split}
\end{equation}
The background field $F_{\alpha\beta}^{\text{M}}$ determines the zeroth-order circular orbit of Sec.~\ref{sec:orbit} via the Lorentz force, whereas Eq.~\eqref{eq:sf} gives the $\mathcal{O}(q^2)$ correction from the particle's own electromagnetic field.

We evaluate this regular force using the mode-sum method.
In Sec.~\ref{sec:force-reconstruction}, we reconstruct the one-sided scalar-harmonic modes of the retarded force.
In Sec.~\ref{sec:reg}, we derive the radial regularization parameters $A^r_\pm$ and $B^r$ to compute $F^r_{\text{self}}$, and show by symmetry that the temporal component $F^t_{\text{self}}$ requires no singular-field subtraction and can be summed directly from the retarded modes.

\subsection{From the vector potential to one-sided scalar force modes}
\label{sec:force-reconstruction}

At an orbital event $x_p = (t_p, r_0, \pi/2, \phi_p)$ with $\phi_p = \Omega t_p$, we extend the particle's four-velocity off the worldline by holding its RN coordinate components $(u^t, u^r, u^\theta, u^\phi)$ fixed at their values at $x_p$.
The retarded electromagnetic force due to the particle's own field is $F^{\alpha,\text{ret}} = q g^{\alpha\beta} \delta F_{\beta\gamma} u^\gamma$.
Since $u^r = u^\theta = 0$ on a circular orbit, its temporal and radial components reduce to
\begin{equation}
\label{eq:fbuild}
\begin{aligned}
 F^{t,\text{ret}} &= -\frac{q u^\phi}{f}\,\delta F_{t\phi}, \\
 F^{r,\text{ret}} &= q f\bigl(u^t \delta F_{rt} + u^\phi \delta F_{r\phi}\bigr),
\end{aligned}
\end{equation}
where $\delta F_{\alpha\beta}$ denotes the retarded field-strength perturbation sourced by the particle.

To perform the angular projection, we define $D_{\ell m} \equiv \sin\theta\,\partial_\theta Y_{\ell m}$.
From Eqs.~\eqref{eq:vexp} and~\eqref{eq:vbasis}, a single vector-potential mode contributes $A_\phi = e^{-i\omega t}(im A^{(3)} Y_{\ell m} - A^{(4)} D_{\ell m})/\lambda$.
Evaluating $\delta F_{r\phi} = \partial_r A_\phi - \partial_\phi A_r$, for instance, gives
\begin{equation}
\label{eq:frphi}
 e^{i\omega t} \delta F_{r\phi}
 = im\left(\frac{(A^{(3)})'}{\lambda} - \frac{A^{(2)}}{rf}\right) Y_{\ell m}
   - \frac{(A^{(4)})'}{\lambda} D_{\ell m}.
\end{equation}
We compute $\delta F_{rt}$ and $\delta F_{t\phi}$ in the same way and substitute them into Eq.~\eqref{eq:fbuild}.
Let $[B]_\pm \equiv \lim_{r \to r_0^\pm} B(r)$ denote the one-sided radial limits at $r = r_0$, with radial derivatives taken prior to the limit.
At $t = t_p$ and $r \to r_0^\pm$, each $(\ell, m)$ mode contributes $e^{-i\omega t_p}(f_{0\pm}^{\alpha,\ell m} Y_{\ell m} + f_{1\pm}^{\alpha,\ell m} D_{\ell m})$ to $F^{\alpha,\text{ret}}$.
For $\ell \ge 1$, the four coefficients are
\begin{equation}
\label{eq:fcoeff}
\begin{aligned}
 f_{0\pm}^{t,\ell m}
 &= \frac{imq u^\phi}{f_0}
    \left[\frac{A^{(1)}}{r} + \frac{i\omega A^{(3)}}{\lambda}\right]_\pm, \\
 f_{1\pm}^{t,\ell m}
 &= -\frac{i\omega q u^\phi}{f_0 \lambda} \bigl[A^{(4)}\bigr]_\pm, \\
 f_{0\pm}^{r,\ell m}
 &= q f_0 u^t
    \left[\left(\frac{A^{(1)}}{r}\right)'
          + \frac{i\omega}{\lambda} (A^{(3)})'\right]_\pm, \\
 f_{1\pm}^{r,\ell m}
 &= -\frac{q f_0 u^\phi}{\lambda} \bigl[(A^{(4)})'\bigr]_\pm.
\end{aligned}
\end{equation}
Here the $A^{(2)}$ contribution to the even-parity radial force is proportional to $i(\omega u^t - m u^\phi)$ and vanishes identically on a circular orbit.
We obtain the radial derivatives in Eq.~\eqref{eq:fcoeff} from the numerical tortoise derivatives via $(A^{(i)})' = f^{-1}\partial_* A^{(i)}$.

We next re-expand $D_{\ell m}$ in scalar spherical harmonics using
\begin{equation}
\label{eq:shift}
 \sin\theta\,\partial_\theta Y_{\ell m}
 = \ell c_{\ell+1,m} Y_{\ell+1,m} - (\ell + 1) c_{\ell m} Y_{\ell-1,m},
\end{equation}
where $c_{\ell m} \equiv \sqrt{(\ell^2 - m^2)/[(2\ell - 1)(2\ell + 1)]}$.
Collecting the coefficients of $Y_{jm}$, evaluating at $(\theta, \phi) = (\pi/2, \phi_p)$, and summing over $m$ yields the one-sided scalar-harmonic force modes,
\begin{equation}
\label{eq:fmode}
\begin{split}
 F_{j,\pm}^{\alpha,\text{ret}}(x_p)
 &= \sum_{m=-j}^{j} e^{-im\Omega t_p} Y_{jm}(\pi/2, \phi_p)
 \Bigl[ f_{0\pm}^{\alpha,jm} \\
 &\quad + (j - 1) c_{jm} f_{1\pm}^{\alpha,j-1,m}
 - (j + 2) c_{j+1,m} f_{1\pm}^{\alpha,j+1,m} \Bigr],
\end{split}
\end{equation}
for $\alpha = t, r$, which are independent of $t_p$ since $\phi_p = \Omega t_p$.
Terms involving $f_{1\pm}^{\alpha,\ell m}$ outside $\ell \ge 1$ and $|m| \le \ell$ vanish, while for the static monopole ($\ell = 0$) the Gauss-law solution of Sec.~\ref{sec:field-matching} gives $f_{0-}^{r,00} = 0$, $Y_{00} f_{0+}^{r,00} = q^2 f_0 u^t / r_0^2$, and $f_{0\pm}^{t,00} = 0$ in the $j = 0$ mode.
Because Eq.~\eqref{eq:shift} couples each odd-parity potential mode of degree $\ell$ to the scalar force modes $j = \ell \pm 1$, evaluating Eq.~\eqref{eq:fmode} through $j_{\max}$ requires odd-parity vector potentials up to $\ell = j_{\max} + 1$.
The one-sided force modes~\eqref{eq:fmode} provide the input for the mode-sum regularization in the next subsection.

\subsection{Mode-sum regularization}
\label{sec:reg}

Denoting the scalar-harmonic degree by $j$ and setting $L \equiv j + 1/2$, we write the mode-sum formula for the radial self-force as
\begin{equation}
\label{eq:ms}
 F^r_{\text{self}} = \sum_{j=0}^{\infty}
 \left(F^{r,\text{ret}}_{j,\pm} - A^r_\pm L - B^r\right),
\end{equation}
where $+$ and $-$ label the one-sided limits approached from $r > r_0$ and $r < r_0$, respectively.
The general mode sum can also contain a subtraction $C^r/L$ and a finite remainder $D^r$.
For an accelerated electric charge, the analysis of Linz, Friedman, and Wiseman~\cite{Linz:2014pka} gives $C^r=D^r=0$ for a smooth extension of the force operator.
Our prescription in Sec.~\ref{sec:force-reconstruction} fixes the coordinate components of $u^\alpha$ and evaluates the metric at the field point. Both factors are smooth near the orbit.
Changing the extension can change $B^r$, so we use this same prescription for the singular and retarded modes.
The higher-order singular modes can be nonzero individually, but their sum after the $A^r_\pm L+B^r$ subtraction vanishes. This last property is needed to exclude a finite offset, even when the mode sum converges.
To derive the regularization parameters $A^r_\pm$ and $B^r$, we choose a reference event on the worldline with $\phi_p = 0$ and examine nearby field points on the same constant-$t$ slice.
Let $\Delta r = r - r_0$, let $\alpha$ be the angular separation on the two-sphere measured from the particle's direction, and let $\beta$ be the azimuthal angle in the tangent plane with $\beta = 0$ pointing along increasing $\phi$.
At small angular separation, $\Delta\phi = \alpha\cos\beta + \mathcal{O}(\alpha^3)$ and $\Delta\theta = \alpha\sin\beta + \mathcal{O}(\alpha^3)$.
Projecting the coordinate separation onto the particle's instantaneous rest space gives the squared spatial distance to quadratic order,
\begin{equation}
\label{eq:dist}
\begin{aligned}
 s_\Delta^2
 &= (g_{\mu\nu} + u_\mu u_\nu)_0\,\Delta x^\mu \Delta x^\nu \\
 &= \frac{(\Delta r)^2}{f_0} + r_0^2\bigl[(\Delta\theta)^2 + U(\Delta\phi)^2\bigr], \\
 U &\equiv 1 + \frac{\mathcal{L}^2}{r_0^2} = f_0 (u^t)^2,
\end{aligned}
\end{equation}
where the last equality follows from $u^\mu u_\mu = -1$ on a circular orbit.
Because the particle moves in the $\phi$ direction, angular separations on a constant-$t$ slice are anisotropic in its instantaneous rest space.

By the spherical-harmonic addition theorem, the $j$ mode of $F^r$ evaluated at $(\theta, \phi) = (\pi/2, 0)$ is
\begin{equation}
\label{eq:proj}
 F_j^r(r) = \frac{2j+1}{4\pi} \int F^r(r, \alpha, \beta)\,
 P_j(\cos\alpha)\sin\alpha\,d\alpha\,d\beta.
\end{equation}
The leading singular part of the radial Coulomb force is $q^2 \Delta r / s_\Delta^3$.
Taking $\Delta r \to 0^\pm$ at fixed $j$ localizes the integral near $\alpha = 0$, where we may set $P_j(1) = 1$.
Introducing $y = r_0 \Delta\theta$ and $v = r_0 \sqrt{U}\,\Delta\phi$, we obtain
\begin{equation}
\label{eq:Aint}
 A^r_\pm L = \frac{q^2 L}{2\pi r_0^2 \sqrt{U}}
 \lim_{\Delta r \to 0^\pm}
 \int_{\mathbb{R}^2} \frac{\Delta r\,dy\,dv}
 {\bigl[(\Delta r)^2/f_0 + y^2 + v^2\bigr]^{3/2}}.
\end{equation}
Integrating in polar coordinates on the tangent plane yields $2\pi\sqrt{f_0}\,\text{sgn}(\Delta r)$, so that
\begin{equation}
\label{eq:A}
 A^r_\pm = \pm \frac{q^2 \sqrt{f_0}}{r_0^2 \sqrt{U}}
         = \pm \frac{q^2}{r_0^2 u^t}.
\end{equation}
Setting $\Delta r = 0$ prior to projection would make the numerator vanish identically and miss the entire one-sided contribution.

Once the leading singular term is removed, we can extract the subleading $1/\alpha$ piece directly at $r = r_0$.
Writing $H(\beta) \equiv 1 + (U - 1)\cos^2\beta$, the leading spatial distance on the sphere is $s = r_0 \alpha \sqrt{H} + \mathcal{O}(\alpha^2)$.
At this order, the radial force receives two contributions, one from the acceleration-induced modification of the local electromagnetic field and the other from the local geometry of the $r = r_0$ sphere and radial basis.

To isolate the acceleration term, we use Riemann normal coordinates $X^\mu$ centered at the reference event. Define $T=-u_\mu X^\mu$ and $s^2=X_\mu X^\mu+T^2$, with $u^\mu$ and $a^\mu$ evaluated at that event. For $T=\mathcal O(s)$, the Detweiler--Whiting singular potential is the half-sum of the retarded and advanced direct terms through order $s^0$ (see Eq.~(18.31) of Ref.~\cite{Poisson:2011nh}). The integral of the smooth tail kernel spans a proper-time interval of order $s$, and curvature corrections to the direct terms also enter at order $s$.

Setting $\tau=0$ at the reference event, we expand the worldline as $z^\mu(\tau)=u^\mu\tau+\tfrac12 a^\mu\tau^2+\mathcal O(\tau^3)$. The null condition is
\[
  s^2-(\tau-T)^2-(a_\nu X^\nu)\tau^2=\mathcal O(s^4).
\]
The roots $T\pm s+\mathcal O(s^2)$ give a mean covariant four-velocity of $u_\mu+a_\mu T+\mathcal O(s^2)$. At each root, half the magnitude of the derivative of the left-hand side with respect to $\tau$ gives the corresponding null distance. Both distances equal $s+(a_\nu X^\nu)(s^2-T^2)/(2s)+\mathcal O(s^3)$. Expanding the ratio gives
\begin{equation}
\label{eq:locA}
 \frac{A^{\text{S}}_\mu}{q} = \frac{u_\mu}{s} + \frac{a_\mu T}{s}
 - \frac{u_\mu (a_\nu X^\nu)(s^2 - T^2)}{2s^3} + \mathcal{O}(s).
\end{equation}
In the instantaneous comoving frame, the time derivative of the spatial potential contributes $-q^2 a^r / s$ to the radial force, while the spatial gradient of the acceleration term in the scalar potential contributes $q^2 a^r (s^2 - T^2)/(2s^3)$.
We differentiate before setting $r=r_0$ because $a_\nu X^\nu$ vanishes to leading order on the sphere but its radial derivative does not.
Since $T = -\mathcal{L}\Delta\phi + \mathcal{O}(\alpha^2)$ on a constant-$t$ slice, we have $T^2/s^2 = (H - 1)/H + \mathcal{O}(\alpha)$.
Adding the two terms gives
\begin{equation}
\label{eq:Facc}
\begin{split}
 F^r_{\text{acc}}
 &= -\frac{q^2 a^r}{2s}\left(1 + \frac{T^2}{s^2}\right) + \mathcal{O}(1) \\
 &= -\frac{q^2 a^r}{2 r_0 \alpha}\,\frac{2H - 1}{H^{3/2}} + \mathcal{O}(1).
\end{split}
\end{equation}

For the geometric Coulomb piece, we express the local separation vector in normal coordinates aligned with the RN coordinate basis at the reference event.
Two points both at $r = r_0$ still have a quadratic radial separation $X^r = -f_0 r_0 [(\Delta\theta)^2 + (\Delta\phi)^2]/2 + \mathcal{O}(\alpha^3)$, while rotating the radial basis from the particle's location to the field point adds a further $f_0 r_0 [(\Delta\theta)^2 + U(\Delta\phi)^2]$ to the numerator of the Coulomb force.
These two terms arise from $\Gamma^r_{AB}\Delta x^A \Delta x^B / 2$ in the coordinate transformation and from the linear variation of the radial basis, with $\Gamma^r_{\theta\theta} = \Gamma^r_{\phi\phi} = -f_0 r_0$ on the equator.
The radial projection of the Coulomb field therefore yields
\begin{equation}
\label{eq:Fgeom}
\begin{split}
 F^r_{\text{geom}}
 &= \frac{q^2 f_0 r_0 \alpha^2}{s^3}\left(H - \tfrac{1}{2}\right) + \mathcal{O}(1) \\
 &= \frac{q^2 f_0}{2 r_0^2 \alpha}\,\frac{2H - 1}{H^{3/2}} + \mathcal{O}(1).
\end{split}
\end{equation}
Equations~\eqref{eq:Facc} and~\eqref{eq:Fgeom} share the same angular factor, so the coefficient of $1/\alpha$ on the sphere is proportional to $f_0 - r_0 a^r$.

To extract $B^r$, we note that $[2\sin(\alpha/2)]^{-1} = 1/\alpha + \mathcal{O}(\alpha)$.
By the generating function of Legendre polynomials, every $j$ mode of this kernel evaluates to $1$ at $\alpha = 0$, so we only need the azimuthal average $\langle G \rangle_\beta \equiv (2\pi)^{-1} \int_0^{2\pi} G\,d\beta$ of the $1/\alpha$ coefficient.
Setting $k^2 \equiv 1 - U^{-1} = r_0^2 \Omega^2 / f_0$ gives $H = U(1 - k^2 \sin^2\beta)$. Defining the complete elliptic integrals of modulus $k$,
\begin{equation}
\label{eq:ellip}
\begin{aligned}
 K(k) &= \int_0^{\pi/2} \frac{d\beta}{\sqrt{1 - k^2 \sin^2\beta}}, \\
 E(k) &= \int_0^{\pi/2} \sqrt{1 - k^2 \sin^2\beta}\,d\beta,
\end{aligned}
\end{equation}
and using $\langle H^{-1/2} \rangle_\beta = 2K(k)/(\pi\sqrt{U})$ and $\langle H^{-3/2} \rangle_\beta = 2E(k)/(\pi\sqrt{U})$, we average Eqs.~\eqref{eq:Fgeom} and~\eqref{eq:Facc} to obtain
\begin{equation}
\label{eq:Bacc}
\begin{aligned}
 B^r_{\text{geom}} &= \frac{q^2 f_0}{\pi r_0^2 \sqrt{U}}\bigl[2K(k) - E(k)\bigr], \\
 B^r_{\text{acc}} &= -\frac{q^2 a^r}{\pi r_0 \sqrt{U}}\bigl[2K(k) - E(k)\bigr] \\
 &= -\frac{q^2 \tilde{q} Q \sqrt{f_0}}{\pi r_0^3}\bigl[2K(k) - E(k)\bigr],
\end{aligned}
\end{equation}
where the last equality uses Eq.~\eqref{eq:acc} and $\sqrt{U} = \sqrt{f_0}\,u^t$. On a given orbit, $B^r_{\text{acc}} / B^r_{\text{geom}} = -r_0 a^r / f_0$, so this explicit acceleration correction is negative for like charges and positive for opposite charges.
Summing the two pieces gives the radial subtraction parameter
\begin{equation}
\label{eq:B}
 B^r = \frac{q^2 (f_0 - r_0 a^r)}{\pi r_0^2 \sqrt{U}}\bigl[2K(k) - E(k)\bigr],
\end{equation}
with $a^r = \tilde{q}Q f_0 u^t / r_0^2$ from Eq.~\eqref{eq:acc}.
The black-hole and particle charges enter $U$ and $k$ through the orbital velocity, while the background Lorentz force also enters the prefactor explicitly through $a^r$.
Setting $Q = 0$ yields $a^r = 0$, $u^t = (1 - 3M/r_0)^{-1/2}$, and $k^2 = M/(r_0 - 2M)$, recovering the Schwarzschild circular-geodesic parameters from Eqs.~\eqref{eq:A} and~\eqref{eq:B}.

In practice, our numerical computation provides the retarded force modes on both sides of the particle.
By Eq.~\eqref{eq:A}, averaging the two one-sided limits cancels $A^r_\pm L$ while leaving $B^r$ unchanged, so Eq.~\eqref{eq:ms} becomes
\begin{equation}
\label{eq:rmean}
 F^r_{\text{self}} = \sum_{j=0}^{\infty} R_j, \quad
 R_j \equiv \frac{F^{r,\text{ret}}_{j,+} + F^{r,\text{ret}}_{j,-}}{2} - B^r.
\end{equation}
The regularized modes $R_j$ fall off starting at $\mathcal{O}(L^{-2})$.
Truncating the numerical sum at $j_{\max}$, using the analytic expression~\eqref{eq:B} for $B^r$, and fitting the highest computed modes to $R_j \simeq \sum_{n=1}^{p} c_{2n} L^{-2n}$, we estimate the uncomputed large-$j$ tail via
\begin{equation}
\label{eq:tail}
\begin{aligned}
 \widehat{F}^r_{\text{tail}}
 &= \sum_{n=1}^{p} c_{2n}\,\zeta\!\left(2n,\, j_{\max} + \tfrac{3}{2}\right), \\
 F^r_{\text{self}} &\simeq \sum_{j=0}^{j_{\max}} R_j + \widehat{F}^r_{\text{tail}},
\end{aligned}
\end{equation}
where $\zeta(s, a) = \sum_{k=0}^\infty (k + a)^{-s}$ is the Hurwitz zeta function and its second argument corresponds to the first omitted mode $j = j_{\max} + 1$.
In the next section, we use the one-sided difference and average of the raw force modes to test $A^r_\pm$ and $B^r$ independently, and assess the tail uncertainty by varying $j_{\max}$ and the fitting window.

We now turn to the temporal component $F^t_{\text{self}}$. Setting $t_p = \phi_p = 0$, the reflection $(t, \phi) \mapsto (-t, -\phi)$ leaves the circular worldline invariant as a point set while exchanging retarded and advanced boundary conditions.
Both the four-current and the four-velocity reverse sign under this map, so their sign changes cancel in the Lorentz-force contraction and the retarded force transforms as a vector into the advanced force. Because $P_j(\cos\alpha)$ and the radial side $\pm$ are invariant under the reflection, we obtain
\begin{equation}
\label{eq:adv}
 F^{r,\text{adv}}_{j,\pm} = F^{r,\text{ret}}_{j,\pm}, \quad
 F^{t,\text{adv}}_{j,\pm} = -F^{t,\text{ret}}_{j,\pm}.
\end{equation}
We extend the local singular field with a smooth window that equals unity near the particle and respects the reflection. Since the Detweiler--Whiting singular field is time symmetric, $F^{t,\text{S}}$ on a constant-$t$ slice is odd under $\phi \mapsto -\phi$ and its projection onto every scalar $j$ mode vanishes.
Thus $A^t_+ = A^t_- = 0$ and $B^t = 0$, even for accelerated circular orbits ($a^r \neq 0$). Consequently, the temporal self-force is given directly by the convergent mode sum
\begin{equation}
\label{eq:tsum}
 F^t_{\text{self}}
 = \frac{1}{2}\sum_{j=0}^{\infty}
   \bigl(F^{t,\text{ret}}_{j,\pm} - F^{t,\text{adv}}_{j,\pm}\bigr)
 = \sum_{j=0}^{\infty} F^{t,\text{ret}}_{j,\pm}.
\end{equation}
Because the temporal coefficients in Eq.~\eqref{eq:fcoeff} depend only on the continuous potential amplitudes, we have $F^{t,\text{ret}}_{j,+} = F^{t,\text{ret}}_{j,-}$.
Static ($m = 0$) modes do not contribute, and nonzero-frequency modes enter in complex-conjugate pairs $(m, -m)$.
By stationarity, $F^t_{\text{self}}$ determines the rate of change of the particle's specific energy $\mathcal{E} = -u_t - \tilde{q} A^{\text{M}}_t$,
\begin{equation}
\label{eq:dEdt}
 \left.\frac{d\mathcal{E}}{dt}\right|_{\text{self}}
 = -\frac{F_{t,\text{self}}}{\mu u^t}
 = \frac{f_0}{\mu u^t} F^t_{\text{self}}.
\end{equation}
In the DeWitt--Brehme--Hobbs equation~\cite{DeWitt:1960fc,Hobbs:1968}, both the background four-acceleration and the nonvanishing RN Ricci tensor produce finite local terms alongside the nonlocal tail integral, including the local Abraham--Lorentz--Dirac force $F^t_{\text{ALD}} = (2q^2 u^t / 3f_0)[\frac{1}{2}f'_0 a^r - (a^r)^2]$ (with $F^r_{\text{ALD}} = 0$).
Extracting $F^t_{\text{self}}$ directly from the retarded field via Eq.~\eqref{eq:tsum} automatically includes all such local and tail contributions.

\section{Numerical results for the electromagnetic self-force}
\label{sec:results}

In this section, we present numerical results for the two independent components of the electromagnetic self-force, $F^r_{\text{self}}$ and $F^t_{\text{self}}$ (with $F^\theta_{\text{self}} = 0$ and $F^\phi_{\text{self}}$ fixed by $u_\alpha F^\alpha_{\text{self}} = 0$), for circular orbits in the fixed RN spacetime.
We adopt the orbit with $r_0/M = 10$, $Q/M = 0.3$, and $\tilde q = 0.1$ as our benchmark configuration.

\subsection{Radial force modes and the acceleration term}
\label{sec:results-modes}

\begin{figure}[htbp]
\centering
\includegraphics[width=0.6\columnwidth]{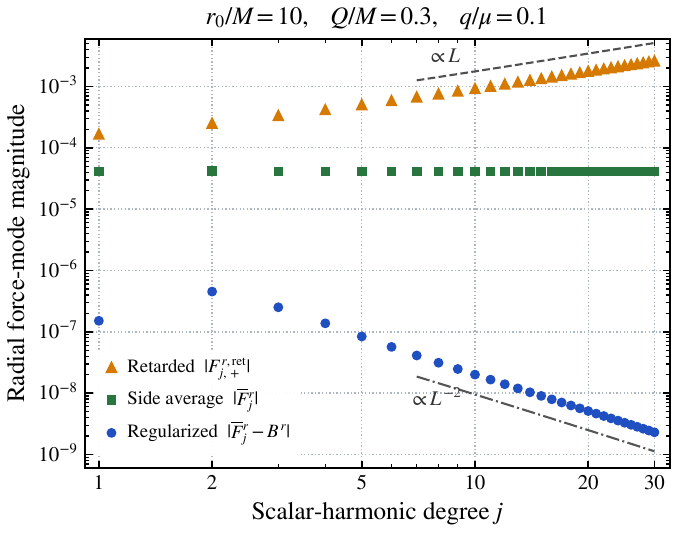}
\caption{Radial force-mode magnitudes on the benchmark orbit.
Orange triangles show the exterior retarded modes $|F^{r,\text{ret}}_{j,+}|$, green squares show the two-sided averages $|\overline{F}^r_j|$, and blue circles show the regularized modes $|\overline{F}^r_j - B^r|$.
The gray dashed and dash-dotted lines indicate the $L$ and $L^{-2}$ reference scalings, respectively.}
\label{fig:rn-force-spectrum}
\end{figure}

Figure~\ref{fig:rn-force-spectrum} illustrates the mode-sum regularization of the radial self-force on the benchmark orbit, with all force modes and subtraction parameters quoted in units of $\eta^2 = (\mu/M)^2$.
In accordance with Eq.~\eqref{eq:A}, the exterior retarded modes $F^{r,\text{ret}}_{j,+}$ grow linearly with $L = j + 1/2$, whereas the interior modes $F^{r,\text{ret}}_{j,-}$ carry the opposite leading sign.
Taking the two-sided average,
\begin{equation}
\label{eq:fbar}
 \overline{F}^r_j
 = \tfrac{1}{2}\bigl(F^{r,\text{ret}}_{j,+} + F^{r,\text{ret}}_{j,-}\bigr),
\end{equation}
cancels the $\mathcal{O}(L)$ divergence and approaches the constant $B^r$ at large $j$.
Subtracting $B^r$ then yields the regularized modes $R_j = \overline{F}^r_j - B^r$, which decay as $L^{-2}$.
By $j = 30$, these three quantities span nearly six orders of magnitude, with $|F^{r,\text{ret}}_{30,+}| \simeq 2.60 \times 10^{-3}$, $|\overline{F}^r_{30}| \simeq 4.10 \times 10^{-5}$, and $|R_{30}| \simeq 2.30 \times 10^{-9}$.
All mode sums reported below use the signed modes and include the $j = 0$ contribution.

We compute the scalar force modes through $j = 30$, with the one-sided radial modes changing by at most $1.42 \times 10^{-16}$ under the boundary, series-order, and tolerance variations detailed in Appendix~\ref{app:master}.
Across all computed $j$, the one-sided jump $(F^{r,\text{ret}}_{j,+} - F^{r,\text{ret}}_{j,-})/(2L)$ reproduces the analytic value $A^r_+ = 8.39236385 \times 10^{-5}$ to a relative precision better than $7.2 \times 10^{-15}$.

\begin{figure*}[htbp]
\centering
\includegraphics[width=0.95\columnwidth]{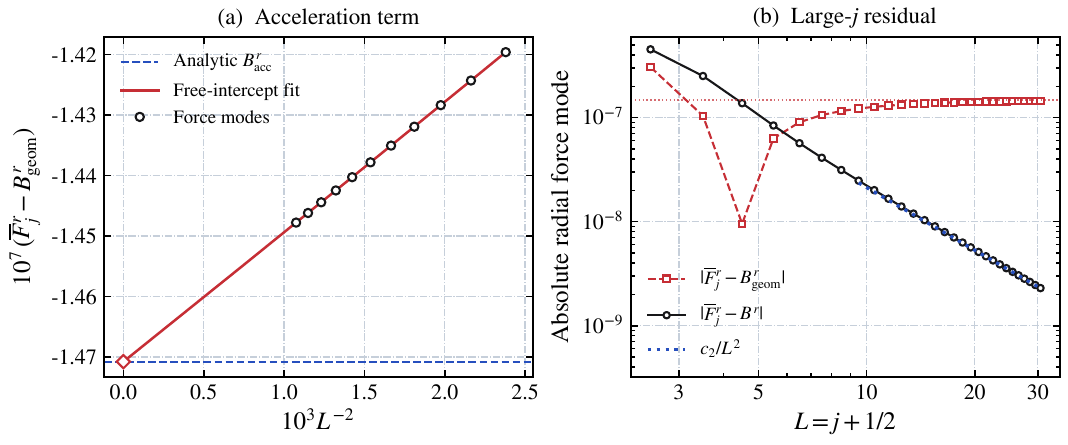}
\caption{Test of the acceleration-dependent subtraction on the benchmark orbit. (a) Black open circles show $\overline{F}_j^r - B_{\text{geom}}^r$ and the red solid curve shows the fit~\eqref{eq:afit}, with the red open diamond marking the extrapolated intercept at $L^{-2} = 0$ and the horizontal blue dashed line giving the analytic $B_{\text{acc}}^r$. (b) Subtracting $B_{\text{geom}}^r$ alone (red open squares connected by dashed lines) leaves an absolute residual approaching $|B_{\text{acc}}^r|$ (horizontal dotted line), whereas subtracting the full $B^r$ (black open circles connected by solid lines) recovers the $c_2/L^2$ falloff (blue dotted line).}
\label{fig:rn-reg-modes}
\end{figure*}

To test the acceleration contribution in $B^r = B^r_{\text{geom}} + B^r_{\text{acc}}$ directly, we subtract only the geometric term $B^r_{\text{geom}}$ from the two-sided averages and fit the modes over $20 \leq j \leq 30$ to
\begin{equation}
\label{eq:afit}
 \overline{F}^r_j - B^r_{\text{geom}}
 = b_0 + b_2 L^{-2} + b_4 L^{-4} + b_6 L^{-6} + \mathcal{O}(L^{-8}),
\end{equation}
with all four coefficients treated as free parameters.
As shown in Fig.~\ref{fig:rn-reg-modes}(a), the fitted intercept $b_0 = -1.47076885 \times 10^{-7}$ agrees with the analytic value $B^r_{\text{acc}} = -1.47076875 \times 10^{-7}$ to an absolute difference of $9.9 \times 10^{-15}$.
Although $B^r_{\text{acc}}$ accounts for only $0.36\%$ of $B^r$ on this orbit, Fig.~\ref{fig:rn-reg-modes}(b) shows that omitting it leaves a nonzero high-$j$ residual approaching $|B^r_{\text{acc}}|$, whereas subtracting the full $B^r$ restores the expected $L^{-2}$ falloff.

\subsection{Benchmark self-force and energy balance}
\label{sec:results-benchmark}

Summing the regularized radial modes and the retarded temporal modes on the benchmark orbit yields, in units of $\eta^2 = (\mu/M)^2$,
\begin{subequations}
\label{eq:bench}
\begin{align}
 F^r_{\text{self}} &\simeq +9.6522452146764 \times 10^{-6}, \label{eq:bench-r} \\
 F^t_{\text{self}} &\simeq -8.6781666227321 \times 10^{-7}. \label{eq:bench-t}
\end{align}
\end{subequations}
The outward radial force includes a fitted $j > 30$ tail contributing $0.71\%$ of the total, with a relative uncertainty of $1.0 \times 10^{-6}$ across variations of the fit order and cutoff.
In the Schwarzschild limit ($Q = 0$, $r_0 = 10M$), our covariant radial force $M^2 F_{r,\text{self}}/q^2 = 1.2098218 \times 10^{-3}$ agrees with the Teukolsky-formalism value $1.20985(2) \times 10^{-3}$ of Ref.~\cite{Torres:2020fye} at the level of its quoted uncertainty, and agrees to $1.2 \times 10^{-8}$ with an independent higher-order mode-sum calculation~\cite{Heffernan:2012su}.

Because the temporal singular modes vanish by symmetry and the two one-sided limits coincide, Eq.~\eqref{eq:bench-t} follows directly from the convergent sum of the retarded modes.
From Eq.~\eqref{eq:dEdt}, the resulting coordinate-time rate of orbital energy loss is
\begin{equation}
\label{eq:ploc}
 P_{\text{loc}}
 \equiv -\mu\left.\frac{d\mathcal{E}}{dt}\right|_{\text{self}}
 = -\frac{f_0}{u^t} F^t_{\text{self}}
 = 5.8329812746548 \times 10^{-7}.
\end{equation}
As an independent check, we compute the electromagnetic energy fluxes radiated to spatial infinity and absorbed by the event horizon from the decoupled even-parity (electric) and odd-parity (magnetic) Maxwell master equations summarized in Appendix~\ref{app:master}.
Summing the radiative multipoles up to $\ell = 22$ gives
\begin{equation}
\label{eq:flux}
\begin{aligned}
 \dot{E}_\infty &= 5.8059995450632 \times 10^{-7}, \\
 \dot{E}_H &= 2.6981729595257 \times 10^{-9}.
\end{aligned}
\end{equation}
Horizon absorption accounts for about $0.46\%$ of the total radiated power and is essential for energy balance.
With $j_{\max} = 30$ and $\ell_{\max} = 22$, the relative balance residual $|\dot{E}_\infty + \dot{E}_H - P_{\text{loc}}| / P_{\text{loc}}$ reaches $6.3 \times 10^{-13}$, providing a stringent end-to-end check of the field solver and temporal mode reconstruction.

\subsection{Dependence on radius and charge sign}
\label{sec:results-charge}

Table~\ref{tab:rn-scan} lists the dimensionless orbital frequency $M\Omega$, the scaled self-force components $M^2 F^r_{\text{self}}/q^2$ and $M^2 F^t_{\text{self}}/q^2$, and the scaled local energy-loss rate $M^2 P_{\text{loc}}/q^2$ across four areal radii, $r_0/M = 8, 10, 12, 15$.
At each radius, we compare like-charge ($q/\mu = +0.1$) and opposite-charge ($q/\mu = -0.1$) orbits around an RN black hole ($Q/M = 0.3$) against a Schwarzschild reference orbit ($Q = 0$).
Although factoring out $q^2$ removes the explicit charge dependence from the source current and Lorentz-force law, reversing $q$ still flips the background radial acceleration and shifts $\Omega$ (lowering it for like charges and raising it for opposite charges).
Across all entries in Table~\ref{tab:rn-scan}, the relative tail-fit uncertainty in $F^r_{\text{self}}$ remains below $2.4 \times 10^{-6}$, while increasing the temporal cutoff from $j = 22$ to $30$ shifts $F^t_{\text{self}}$ by less than $7.3 \times 10^{-13}$.

\begin{table*}[tb]
\centering
\caption{Orbital frequency, scaled electromagnetic self-force components, and local energy-loss rate for circular orbits in RN and Schwarzschild  spacetimes at four areal radii. 
The radial component $F^r_{\text{self}}$ includes modes through $j_{\max} = 30$ together with a fitted large-$j$ tail.}
\label{tab:rn-scan}
\begin{ruledtabular}
\begin{tabular}{rrrrrrr}
$r_0/M$ & $Q/M$ & $q/\mu$ & $M\Omega$ & $10^3 M^2 F^r_{\text{self}}/q^2$ & $10^4 M^2 F^t_{\text{self}}/q^2$ & $10^4 M^2 P_{\text{loc}}/q^2$ \\
\hline
8 & 0.3 & +0.1 & 0.04341216 & 1.87398 & -2.3989122 & 1.4316335 \\
8 & 0.0 & $\pm$ 0.1 & 0.04419417 & 1.88080 & -2.6272633 & 1.5577755 \\
8 & 0.3 & -0.1 & 0.04446874 & 1.88455 & -2.7067214 & 1.6077023 \\
10 & 0.3 & +0.1 & 0.03107769 & 0.96522 & -0.8678167 & 0.5832981 \\
10 & 0.0 & $\pm$0.1 & 0.03162278 & 0.96786 & -0.9429953 & 0.6311732 \\
10 & 0.3 & -0.1 & 0.03187612 & 0.96945 & -0.9790041 & 0.6556799 \\
12 & 0.3 & +0.1 & 0.02364940 & 0.56112 & -0.3893505 & 0.2818406 \\
12 & 0.0 & $\pm$0.1 & 0.02405626 & 0.56233 & -0.4211632 & 0.3039483 \\
12 & 0.3 & -0.1 & 0.02427734 & 0.56312 & -0.4391797 & 0.3169951 \\
15 & 0.3 & +0.1 & 0.01692794 & 0.28873 & -0.1494754 & 0.1161100 \\
15 & 0.0 & $\pm$0.1 & 0.01721326 & 0.28920 & -0.1610249 & 0.1248217 \\
15 & 0.3 & -0.1 & 0.01739149 & 0.28953 & -0.1685832 & 0.1306603 \\
\end{tabular}
\end{ruledtabular}
\end{table*}

\begin{figure}[htbp]
 \centering
 \includegraphics[width=0.8\linewidth]{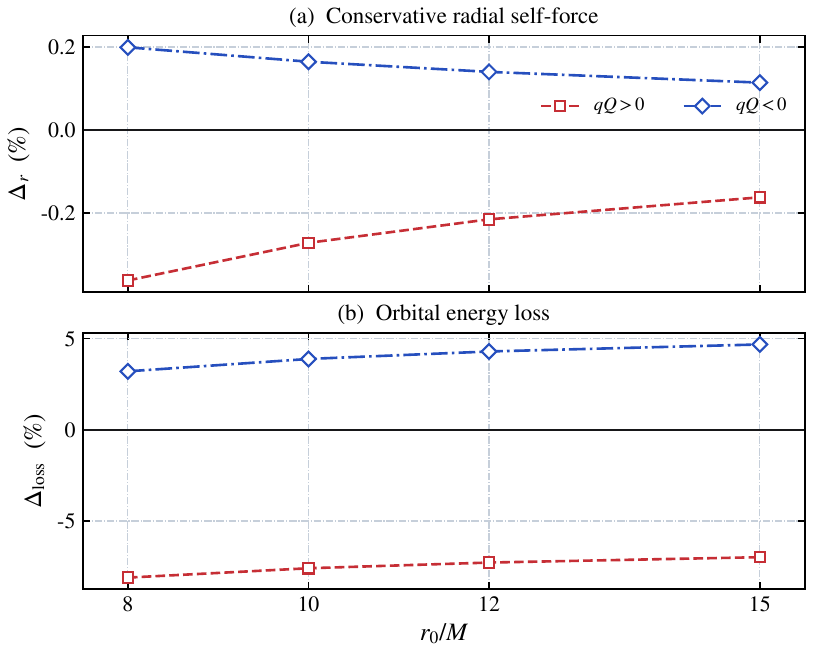}
 \caption{Percentage deviations from a Schwarzschild circular orbit at the same areal radius ($Q/M = 0.3$, $|q|/\mu = 0.1$) for (a) the scaled contravariant radial self-force $M^2 F^r_{\text{self}}/q^2$ ($\Delta_r$) and (b) the scaled orbital energy-loss rate $M^2 P_{\text{loc}}/q^2$ ($\Delta_{\text{loss}}$).
Red open squares connected by dashed lines denote like charges ($qQ > 0$), and blue open diamonds connected by dash-dotted lines denote opposite charges ($qQ < 0$), with the connecting lines serving as guides to the eye.
The horizontal black solid lines at zero mark the Schwarzschild reference.}
 \label{fig:rn-charge-scan}
\end{figure}

To quantify the deviations from Schwarzschild at fixed $r_0/M$, we define
\begin{equation}
\label{eq:delta}
 \Delta_X = 100\%\left(\frac{X_{\text{RN}}}{X_{\text{Schw}}} - 1\right),
 \quad X \in \{M^2 F^r_{\text{self}}/q^2,\, M^2 P_{\text{loc}}/q^2\},
\end{equation}
and plot the radial and energy-loss shifts, $\Delta_r$ and $\Delta_{\text{loss}}$, in Fig.~\ref{fig:rn-charge-scan}.

Figure~\ref{fig:rn-charge-scan} shows a sharp contrast between the conservative and dissipative components.
The radial self-force remains outward across all sampled orbits, lying slightly below the Schwarzschild value for like charges and slightly above it for opposite charges, with $|\Delta_r|$ decreasing monotonically from $0.36\%$ and $0.20\%$ at $8M$ to $0.16\%$ and $0.11\%$ at $15M$.
By contrast, the orbital energy-loss rate is more than an order of magnitude more sensitive to the charge sign and behaves oppositely with radius: at $r_0 = 10M$, $P_{\text{loc}}$ shifts by $-7.59\%$ for like charges and $+3.88\%$ for opposite charges, and the opposite-charge excess grows from $+3.21\%$ at $8M$ to $+4.68\%$ at $15M$ even as $\Delta_r$ diminishes.

This behavior is governed by weak-field physics.
At large radius, the leading dipole luminosity scales as $q^2 r_0^2 \Omega^4$, while the circular-orbit balance gives $r_0^3 \Omega^2 / M = 1 - qQ/(\mu M) + \mathcal{O}(M/r_0)$ (for $ q Q/(\mu M) < 1$).
Because the Coulomb-induced frequency shift persists at arbitrarily large separation, $\Delta_{\text{loss}}$ approaches a finite asymptotic offset,
\begin{equation}
\label{eq:dip}
 \lim_{r_0/M \to \infty} \Delta_{\text{loss}}
 = 100\%\left[\left(1 - \frac{qQ}{\mu M}\right)^2 - 1\right],
\end{equation}
which predicts $-5.91\%$ for like charges and $+6.09\%$ for opposite charges at $|qQ|/(\mu M) = 0.03$.
Even at $r_0 = 10M$, the simple dipole ratio $(\Omega_{\text{RN}}/\Omega_{\text{Schw}})^4 - 1$ gives $-6.72\%$ and $+3.24\%$, accounting for most of the full-field shifts.
For the radial self-force, however, the leading weak-field contribution is the mass-induced curvature repulsion $q^2 M/r_0^3$~\cite{Pfenning:2000zf,Torres:2020fye}; since the $Q^2/r_0^2$ metric term is subleading and flat-spacetime radiation reaction is purely tangential for uniform circular motion, $\Delta_r$ vanishes at large radius.

\section{Conclusion and discussion}
\label{sec:conclusion}

In this work, we have developed a frequency-domain framework to compute the electromagnetic self-force on a charged particle moving on circular orbits in a fixed Reissner-Nordstr\"om spacetime.
Working in the Lorenz gauge, we decomposed the retarded vector potential into covariant vector spherical harmonics, constructed the inhomogeneous radial solutions via boundary matching, and projected the local force onto scalar spherical harmonics for mode-sum regularization.
Because the background electric field renders the circular orbit nongeodesic, we derived the explicit mode-sum regularization parameters $A^r_\pm$ and $B^r = B^r_{\text{geom}} + B^r_{\text{acc}}$ for accelerated circular worldlines, and showed by reflection symmetry that the temporal singular modes vanish identically even for $a^r \neq 0$, allowing direct summation of the retarded temporal modes.

Our numerical calculations verify both the Lorenz-gauge field solver and the accelerated regularization prescription, confirming the analytic acceleration contribution $B^r_{\text{acc}}$ required to restore $L^{-2}$ mode decay, high-precision energy balance between the local temporal self-force and the asymptotic boundary fluxes, and close agreement with published Schwarzschild results~\cite{Torres:2020fye,Heffernan:2012su}.
Comparing like- and opposite-charge RN orbits against Schwarzschild orbits at the same areal radius also shows a distinct difference between the two components after factoring out $q^2$: relative to Schwarzschild, $F^t_{\text{self}}$ (and the associated orbital energy-loss rate) exhibits much larger charge-sign-dependent shifts that approach a finite offset at large radius, whereas $F^r_{\text{self}}$ undergoes only small deviations that decay with radius.
This occurs because the background Coulomb force shifts the orbital frequency at leading Newtonian order and is strongly amplified by the $\Omega^4$ scaling of dipole radiation, while the leading radial self-force is dominated by the mass-induced curvature repulsion $q^2 M/r_0^3$ with only subleading corrections from the black-hole charge.

This study isolates the test-field electromagnetic self-force on accelerated circular orbits in a prescribed RN geometry using only the leading-order mode-sum regularization parameters.
In the future, incorporating higher-order regularization parameters can accelerate large-multipole convergence, and extending the calculation to eccentric orbits will test time-varying radial motion and acceleration.
Modeling full electrovacuum binaries will further require incorporating linearized metric perturbations coupled to the electromagnetic field and advancing toward second-order self-force calculations.

\begin{acknowledgments} 
This research is supported in part by the National Natural Science Foundation of China under Grants No. 12535002, No. 12588101, and No. 12505076, and the Ningbo Science \& Technology Bureau under program grant No. 2024DJRC010009.

\end{acknowledgments}

\appendix
\section{Maxwell master fields and flux normalization}
\label{app:master}

For radiative multipoles ($\ell \ge 1$), we define the even-parity (electric) and odd-parity (magnetic) master variables $X^{\text{e}}_{\ell m} = r^2\delta F_{rt}^{\ell m}$ and $X^{\text{o}}_{\ell m} = A^{(4)}_{\ell m}$ using the Fourier convention of Eq.~\eqref{eq:vfreq}.
Away from the worldline ($r \neq r_0$), Maxwell's equations reduce to the decoupled radial wave equation
\begin{equation}
 \left(\partial_*^2 + \omega^2 - f\frac{\lambda}{r^2}\right) X^{p}_{\ell m} = 0,
 \qquad p \in \{\text{e}, \text{o}\}.
\end{equation}
In the even-parity sector, $X^{\text{e}}_{\ell m}$ and its tortoise derivative are related to the Lorenz-gauge radial amplitudes off the orbit by (suppressing $\ell m$ indices)
\begin{equation}
 X^{\text{e}} = r^2\left[\left(\frac{A^{(1)}}{r}\right)' + \frac{i\omega A^{(2)}}{r f}\right],
 \qquad
 \partial_* X^{\text{e}} = \lambda\frac{A^{(1)}}{r} + i\omega A^{(3)},
\end{equation}
where the second relation follows from the vacuum time component of Maxwell's equations.
With the jump convention of Eq.~\eqref{eq:jumps}, the distributional source $[\partial_* X]\delta(r_* - r_{*0}) + [X]\partial_*\delta(r_* - r_{*0})$ is specified by
\begin{equation}
\label{eq:master-jumps}
\begin{aligned}
 {}[X^{\text{e}}] &= 4\pi q Y_{\ell m,p}^*, & [\partial_* X^{\text{e}}] &= 0, \\
 {}[X^{\text{o}}] &= 0, & [\partial_* X^{\text{o}}] &= 4\pi q \Omega (\partial_\theta Y_{\ell m})_p^* .
\end{aligned}
\end{equation}

For each nonstatic mode ($\omega > 0$), let $h$ and $g$ denote homogeneous solutions normalized to $h \sim e^{-i\omega r_*}$ as $r_* \to -\infty$ and $g \sim e^{i\omega r_*}$ as $r_* \to +\infty$, respectively.
Matching across $r_0$ yields the inhomogeneous solutions $Z_H h$ ($r < r_0$) and $Z_\infty g$ ($r > r_0$), with asymptotic wave amplitudes
\begin{equation}
 Z_H = \frac{g[\partial_* X] - (\partial_* g)[X]}{W},
 \qquad
 Z_\infty = \frac{h[\partial_* X] - (\partial_* h)[X]}{W},
\end{equation}
where $W = h\partial_* g - g\partial_* h$ is the constant Wronskian and all functions on the right-hand sides are evaluated at $r_0$.
Integrating the electromagnetic stress-energy tensor quadratic in $\delta F_{\alpha\beta}$ over spheres at infinity and the horizon gives the positive radiated and absorbed powers,
\begin{equation}
 \dot{E}_b = \sum_{\ell=1}^{\ell_{\max}} \sum_{m=1}^{\ell}
 \frac{\omega^2}{2\pi\lambda}
 \left(|Z^{\text{e}}_{b,\ell m}|^2 + |Z^{\text{o}}_{b,\ell m}|^2\right),
 \qquad b \in \{\infty, H\}.
\end{equation}
Here, static modes ($m = 0$) carry no flux, combining each $\pm m$ pair contributes a factor of $2$ (reducing $(4\pi\lambda)^{-1}$ to $(2\pi\lambda)^{-1}$), and the $1/\lambda$ factor arises from the angular norm $\lambda$ of the vector harmonics together with the $1/\lambda$ scaling of each radiative angular field component.

Both the nonstatic Lorenz-gauge potential equations and the radial master equations are integrated using an eighth-order embedded Prince--Dormand Runge--Kutta solver.
In our baseline setup, boundary data are initialized from 14th-order asymptotic series at $r_{\text{in}} = r_+ + 0.018 M/\max(1,\lambda/60)$ and $\omega r_{\text{out}} = \max(50,\lambda/3)$, with relative and absolute tolerances of $10^{-12}$ and $10^{-14}$.
To check numerical convergence, we also perform a refined calculation using 20th-order boundary series at $r_{\text{in}} = r_+ + 0.009 M/\max(1,\lambda/60)$ and $\omega r_{\text{out}} = \max(75,\lambda/2)$ with tolerances of $10^{-13}$ and $10^{-15}$.
The flux solver shares the odd-parity radial integrator with the potential calculation, imposes the independent matching conditions~\eqref{eq:master-jumps}, and takes no local force data as input.
Table~\ref{tab:flux} shows the resulting energy-balance residual on the benchmark orbit as $\ell_{\max}$ increases while the local temporal sum is held fixed at $j_{\max} = 30$.
Once the flux sum reaches the numerical error floor, partial cancellation between errors in the local and boundary sums can occur, so the slightly smaller residual in the baseline column at $\ell_{\max} = 22$ does not imply higher flux accuracy.

\begin{table}[htbp]
\centering
\caption{Relative energy-balance residual $|\dot{E}_\infty + \dot{E}_H - P_{\text{loc}}|/P_{\text{loc}}$ on the benchmark orbit as a function of the flux multipole cutoff $\ell_{\max}$. The local temporal mode sum is fixed at $j_{\max} = 30$ in both columns.}
\label{tab:flux}
\begin{ruledtabular}
\begin{tabular}{rcc}
$\ell_{\max}$ & Baseline flux & Refined flux \\
\hline
12 & $1.02\times10^{-9}$ & $1.02\times10^{-9}$ \\
16 & $7.46\times10^{-13}$ & $2.05\times10^{-13}$ \\
22 & $9.06\times10^{-14}$ & $6.32\times10^{-13}$ \\
\end{tabular}
\end{ruledtabular}
\end{table}


%

\end{document}